\documentclass{article}
\usepackage{graphicx} 
\usepackage{jheppub}
\usepackage{cleveref}
\usepackage{multirow}
\usepackage{graphicx}
\usepackage{subcaption}
\usepackage{caption}
\usepackage{booktabs} 
\usepackage{amssymb, amsmath}
\usepackage[compat=1.0.0]{tikz-feynman}
\usepackage[bitstream-charter]{mathdesign}
\SetMathAlphabet{\mathcal}{normal}{OMS}{cmsy}{m}{n}\SetMathAlphabet{\mathcal}{bold}{OMS}{cmsy}{b}{n} 
\usepackage[normalem]{ulem}
\usepackage{xcolor}
\usepackage{cancel}

\newcommand{\met}{\textrm{mET}} 
\newcommand{\mET}{\met}
\newcommand{\ellmetgamma}{\ell + \met + \gamma}

\newcommand{\mgfive}{\textsc{MG5\_aMC@NLO}}

\newcommand{\mWref}{M_{W,\rm{ref}}}
\definecolor{plotRed}{HTML}{E8122D}
\definecolor{plotOrange}{HTML}{FE8C01}
\definecolor{plotGreen}{HTML}{00A651}
\definecolor{plotBlue}{HTML}{1665FF}
\newcommand{\BR}{{BR}}

\usepackage{comment}

\title{Enlightening BSM in $W$ boson mass measurements}

\author[a]{Kaustubh Agashe,}
\author[b]{Roberto Franceschini,}
\author[c]{Shufang Su}
\author[b,d]{and Xing Wang}

\affiliation[a]{Maryland Center for Fundamental Physics, University of Maryland,
College Park, MD 20742, USA}
\affiliation[b]{Universit\`a degli Studi Roma Tre and INFN, 00146 Rome, Italy}
\affiliation[c]{Department of Physics, University of Arizona,
Tucson, AZ 85721, USA}

\affiliation[d]{Institut de F\'isica d'Altes Energies (IFAE),
The Barcelona Institute of Science and Technology (BIST),
Campus UAB, 08193 Bellaterra, Barcelona, Spain}

\emailAdd{kagashe@umd.edu}
\emailAdd{roberto.franceschini@uniroma3.it}
\emailAdd{shufang@arizona.edu}
\emailAdd{xwang@ifae.es}

\abstract{The high-precision $M_W$ measurements by CMS, ATLAS and CDF collaborations can be harnessed to probe BSM in the  $( \ell +\met )$ channel.
A simultaneous fit of the differential distribution to $M_W$ and BSM parameters leads to { degeneracy}. 
In this work, we investigate how to disentangle such BSM physics from $M_W$ determination by performing another $M_W$ analysis in $\ellmetgamma$ channel.
We illustrate the general principle with various models chosen to exemplify the features of the spectra that can be affected by BSM physics. In particular, we focus on models of light new physics produced on-shell at the LHC. In an MSSM set-up, we show how a bias in $M_W$ measurement could be induced in the $\ellmetgamma$ channel, but  not in the standard $M_W$  measurement channel $\ell+\met$.
Whereas, in the case of $W$ boson decaying into a heavy neutrino, we find that the photon channel maps-out 
a  non-overlapping allowed region in the ($M_W$ $+$ BSM) parameter space as compared to the no photon final state.
Overall, we advocate  broadening the  $M_W$ measurement analysis with the inclusion of other channels, such as the associated production with photon, to probe BSM effects therein, as well as a cross-check of SM itself, emphasizing the complementarity between these two analyses. 
}

\newcommand{\bea}{\begin{eqnarray}}
\newcommand{\eea}{\end{eqnarray}}

\usepackage{placeins} 
\begin{document}

\maketitle

\section{Introduction}

CMS \cite{CMS:2024lrd}, ATLAS \cite{ATLAS:2024erm} and CDF \cite{CDF:2022hxs} collaborations have recently performed high-precision (with $\sim 10$ MeV error) measurements of the mass of the $W$ boson ($M_W$). 
These analyses, assuming the Standard Model (SM) as the underlying model, 
use the decay of $W$ boson into a charged lepton and neutrino,
\begin{equation}
 p p \to W \to \ell \nu\,, \label{eq:pp-to-ellnu}
\end{equation}
henceforth referred to as the $(\ell + \met)$ channel, with $\ell=e,\mu$.
As we demonstrate in this paper, this could be but the first (albeit crucial) step in an extensive program involving $M_W$ measurements at the LHC and the HL-LHC.

Given the extraordinary precision on $M_W$ achieved at hadron colliders, it is crucial to validate   the above measurement in as many ways as possible. 
Indeed, a precise measurement of the $W$-boson mass  is one of the most stringent tests of the SM electroweak sector. Radiative corrections, commonly encoded in the $\Delta r$ parameter~\cite{Sirlin:1980nh,Hollik:1988ii,Erler:2019hds},  capture contributions from heavy particles such as the top quark and the Higgs boson in the $W$ boson mass. A high-precision determination of $M_W$ overconstrains the SM or any new physics model, and tests whether the measured values of $M_W$, $M_Z$, $M_t$, $M_H$, and other precision observables are mutually consistent. Therefore, it is a primary goal of the LHC and the HL-LHC, as well as other future colliders, to measure this mass as precisely as possible.

In light of
the complexity of the current measurements and the high stakes involved therein, it is crucial to exploit all opportunities to get additional insights from the precision extraction of $M_W$ at the LHC. A main route we propose to follow is to  measure $M_W$ in additional channels on top of the $q\bar q^\prime$ annihilation process that dominates Eq.~(\ref{eq:pp-to-ellnu}).
This proposal is aligned with the programs of the LHC experiments to measure crucial SM parameters in multiple channels and with multiple methods, e.g. top quark mass measurements~\cite{Corcella:2019tgt,Cortiana:2015rca,Juste:2013dsa,CMS:2024irj,Myllymaki:2024uje,Vos:2016tof,Hoang:2020iah,Nason:2017cxd}, Higgs boson mass \cite{ATLAS:2023oaq,ATLAS:2015yey} and similar multi-measurement combinations that can be envisaged for total widths, couplings and other properties~\cite{CMS:2026pnw, ATLAS:2024mhs, CMS:2024eka, ATLAS:2022aof, CMS:2020ezf, ATLAS:2019hhu}.

In this work, we propose to follow a similar path to scrutinize the measurement of $M_W$ using $W$ boson production {\em in association with a photon}, which, assuming leptonic decay of the $W$, gives   a final state 
$( \ellmetgamma )$; in the following we will dub this simply as the ``photon'' channel
\begin{equation}
  p p \to W \gamma \to \ellmetgamma \,.
  \label{eq:gamma-signal}
\end{equation}
Our  proposal relies on the observation that using the future HL-LHC dataset, this channel can give a statistical uncertainty competitive with the current systematics-limited measurement in the $\ell+\met$ channel. Being a measurement   based on a different final state,  it could be complementary to the standard method because  systematic uncertainties enter each analysis in quantitatively different ways.
The exact merits of the method  as a test of the control over systematic uncertainties will be left to future work, as  much depends on the details of the treatment of SM predictions, including both QCD and QED/EW corrections. We shall instead focus on beyond the SM (BSM) effects that can induce disagreement between the $M_W$ extracted from the $\ell+\mET$ and the $\ellmetgamma$ channels.

If the SM is the correct theory, the LHC program of multiple measurements of $M_W$ should return     measurements all compatible within the uncertainties.  In case of a disagreement, one can explore the possibility of a BSM contribution in the event distribution used for the measurement, thus introducing a bias in the extracted $M_W$ in one or more measurements.  Even if measurements agree, their status should be compared with the EW fit and the compatibility of $M_W$ with the SM hypothesis. In case of a disagreement, the EW fit might itself point toward specific heavy new physics responsible for the discrepancy~\cite{Lu:2022bgw,Strumia:2022qkt,deBlas:2022hdk,Asadi:2022xiy,Bagnaschi:2022whn,Fan:2022yly,Balkin:2022glu}, which could be in the reach of the LHC and tested (see e.g. for concrete examples Refs.~\cite{Heeck:2022fvl,Butterworth:2022dkt,Bahl:2022gqg,Lee:2022gyf,Babu:2022pdn,Cao:2022mif,Crivellin:2022fdf,Du:2022fqv}).

In the complex landscape of relations among the measurements of $M_W$, the EW fit, and direct searches, the simplest scenario is the one in which the $M_W$ measurements do not show significant disagreement among different channels, but may disagree with the value that corresponds to the SM in the EW fit from loop corrections.
In such a scenario we have already argued that the direct determination of $M_W$ can be affected by new physics in a quantitatively significant way, possibly exceeding the 10~MeV level~\cite{Agashe:2023itp}. As a consequence of this observation we argued that the logic for $M_W$ anomalous measurements to be fixed by heavy new physics is partial, as the measurement itself can be biased by light new physics.

More precisely, in~\cite{Agashe:2023itp} we have shown that the possible pollution of BSM in the measurement  requires one to perform 
a {\em simultaneous} fit of the $( \ell + \met)$
data to the hypothesis of LHC data being produced by the sum of SM { and } BSM, i.e., add to the SM template (depending on $M_W$) a BSM contribution for $p_T^{\ell }$ or other kinematic variable used to extract $M_W$.
A BSM contribution can distort the same kinematic distributions as a shift in $M_W$, so that the two effects can compensate each other and become ``degenerate'' in the fit.
Such a simultaneous fit of SM and a BSM component would lead to a joint determination of $M_W$ (assuming other relevant SM parameters being very well-known)  and of the parameters of the BSM models considered. Leveraging 
the high-precision $M_W$ measurements of CMS \cite{CMS:2024lrd}, ATLAS \cite{ATLAS:2024erm} and CDF \cite{CDF:2022hxs}, a bound on BSM can be put. Remarkably, this bound can be put irrespective of the value of $M_W$ from fit to EW data.

\begin{figure}\centering
  \includegraphics[width=0.87 \linewidth]{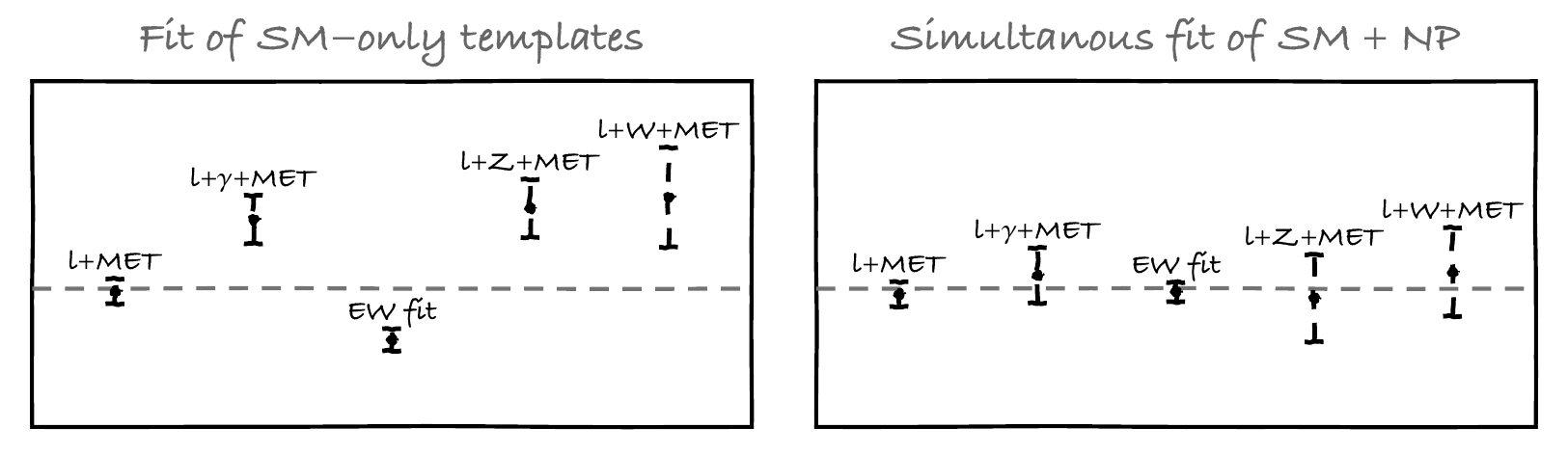}
  \caption{(Cartoon of) Status of the agreement of several  measurements of $M_W$ if one insists on using templates made from pure SM or allows a component of new physics. The dashed line corresponds to an arbitrary reference value to aid the comparison of the measurements. \label{fig:cartoon}}
\end{figure}

Because a shift in $M_W$ and BSM effects can produce similar spectral distortions, there is an inherent degeneracy between the two when using just $( \ell + \met )$ spectral information as indicated above. 
The situation can be even richer with $M_W$ values extracted from different channels and different methods in mild or stronger disagreement depending on the type of new physics that pollutes the kinematic distribution used for the measurement. 
Fig.~\ref{fig:cartoon} shows a cartoon of a possible situation of bias induced by new physics (left panel) and a possible reabsorption of these biases in a fit in which a new physics contribution is added to each measurement, as well as in the EW fit.\footnote{The figure also presents measurements in channels $WW$ and $WZ$ on which we comment in the conclusion section.}
Adding more final states for the measurements of $M_W$ is the main   strategy we advocate   to resolve this degeneracy. We devote the rest of the paper to describe how to carry out a first step in this direction by combining the $\ell+\met$ and $\ellmetgamma$ for the measurement of $M_W$ and illustrating for which kinds of new physics this brings advantages and for which it does not.

The rest of the paper is organized as follows. We begin in \Cref{sec:l-met-and-ell-gamma-met} with a review of the earlier work of probing BSM directly using the $M_W$ measurement in the $( \ell + \met)$ channel.
We then illustrate in \Cref{sec:ell-gamma-met-measurement}  the  $( \ellmetgamma)$  final state for the $M_W$ measurement. We  present in \Cref{sec:MSSM-model} an MSSM benchmark point,  not studied in our earlier works, with a significant contribution to the photon channel, but not contributing much to the $( \ell + \met)$ channel.
In \Cref{sec:combined-analysis}, we present the combined analyses of both channels for several models, including the MSSM one and those considered in previous work. We conclude in \Cref{sec:conclusions-and-outlook}.

\section{\texorpdfstring{$W$ mass measurement in $\ell + \met$ channel and $\ellmetgamma$ channel}{W mass measurement in ℓ+mET channel and ℓ+mET+γ channel}}
\label{sec:l-met-and-ell-gamma-met}

The ATLAS and CMS determination of $M_W$ are based on the precise measurements of $\ell+\met$ channel:  at the level of $10^{-3}$ on the $p_{T}^{\ell}$  spectrum~\cite{CMS:2024lrd}.   It is therefore sensitive to new physics contributions at the same order. Such contributions could be introduced by heavy new physics, such as an EFT contributing to the production of the final state selected for $M_W$ measurements,  or due to light new physics. 

The case of light new physics is very rich, as the models and types of modifications of the spectrum can take several model-dependent forms. In Refs.~\cite{Agashe:2023itp,Agashe:2024owh},  we identified a few ``directions'' in signature space  to understand what kind of BSM effects the high precision $M_W$ measurements can be sensitive to.  There are three main directions: $i$) modification of the production mechanisms; $ii$) modification of the $W$ decay; $iii$) and the production of $W$-like final states, i.e. $\ell+\met$ from sources that do not contain an on-shell $W$ boson. 

The modification to decay is particularly interesting, as  BSM physics can give rise to $W\to \ell + \met + X $ in many different ways. We studied a BSM two-body decay case in which $X$ is absent and mET is entirely due to an invisible 4th neutrino, or many-body decay cases in which the mET has a phase space of its own. One concrete example is a three-body decay via an off-shell neutrino   radiating a neutrinophilic scalar $\nu ^* \to \nu \phi $.  Later works studied the case of an EFT modification of the $W\ell\nu$ vertex \cite{Alonso:2025gzl} in which the mediators do not appear explicitly, but the contact-interaction from the EFT modifies the kinematics of the decay. 
Other possibilities exist and are worth studying to fully appreciate the types of signal to which precision measurements in the $W$ boson kinematics can be sensitive.

As evident from our works \cite{Agashe:2023itp,Agashe:2024owh}, several types of BSM models can in principle affect the $W$ boson mass determination.  Therefore, a precise measurement of $M_W$ can not only be used to test the SM, but also as a probe of new physics beyond the SM. Such a study leveraged the high precision of the data collected at the LHC, rather than the high energy that the machine can achieve. This search through precision measurement emerged as a unique pathway for the LHC to be sensitive to new physics that leaves very faint traces and mostly appears in the domain of energy scale similar to that populated by SM processes. 

Note that this approach, based on searching in the bulk of the kinematic distributions instead of in the tails, requires extraordinary control of the systematic uncertainties.  Theoretical uncertainties include higher order effects in  perturbation theory for SM, and, in some cases, may also be due to orders beyond the leading one for the BSM signals. 

In this paper, we explore possible new channels that arise from $W$ associated production.
In particular we argue that $W$ production associated with a photon can not only serve as a $W$ mass  measurement in a multi-measurements strategy, but it can also be sensitive to BSM contributions. The power as a test of BSM, as we will discuss, is increased when associated production is combined with the inclusive channel of $\ell +\met$.

{To illustrate the BSM case for  $\ell+\met+\gamma$ channel,  we consider several BSM scenarios in the current study. These are useful as templates for the kind of effects that can, or cannot, be seen in the two channels. For a coarse classification we can label them as ``yes'' (``no'') if they produce (don't produce) a measurable shift in the kinematic distributions of $\ell+\met$ and $\ell+\met+\gamma$ channels.}

{
\begin{itemize}
    
\item{Yes-Yes}: A scenario with a fourth neutrino, labeled $\nu_4$, directly interacting with $W$. The main phenomenological consequence is the opening of BSM $W\to \nu_4 \ell_i$ decays to the SM lepton $\ell_i$,  each with a partial width proportional to $|U_{4 i}|^2$, for $U_{4i}$ being the mixing parameter.  Such decay  can provide sizable contributions to both $\ell + \mET$ and $\ellmetgamma$. This scenario was already studied in \cite{Agashe:2023itp,Agashe:2024owh} for the $\ell + \met$ channel. In \Cref{sec:heavy-neutrino},  we  present its contribution to the $\ell + \met + \gamma$ channel. 

\item{No-Yes}: An MSSM electroweakino scenario, which has a negligible contribution to the main mass measurement channel of $\ell + \met$, while it has the potential to contaminate the measurement once an extra photon is required. This scenario has not been considered in earlier works \cite{Agashe:2023itp,Agashe:2024owh}. We present an MSSM benchmark point with a sizable contribution to the $\ell+\met+\gamma$ channel in  \Cref{sec:MSSM-model} and discuss its impact on the $M_W$ measurements in \Cref{sec:MSSM-combined}.

\item{Yes-No}: Scenarios featuring a new interaction for the SM neutrinos that gives rise to $W\to \ell \phi \nu$ decay for a neutrinophilic scalar $\phi$ or a hadrophilic $Z'$ that modifies the production mechanism of the $W$ boson by adding  $pp \to W Z'$. These models have been studied in~\cite{Agashe:2023itp,Agashe:2024owh} where it was found that there can be a sizable contribution to $\ell+\met$ depending on the choice of model parameters. New physics parameters are the mass of the neutrinophilic scalar, $m_\phi$, and its coupling to neutrinos of flavor $ij$ denoted by $\lambda_{ij}$ for the neutrinophilic model, and the mass of the gauge boson, $M_{Z^\prime}$, and its coupling to SM quarks, $g_{Z^\prime_B}$ for the hadrophilic gauge boson model. As discussed in \Cref{sec:neutrinophilic-combo} and \Cref{sec:hadrophilic-combo}, it is much harder to get large  effects in the $\ellmetgamma $ channel for these two models, while the effects in the $\ell+\met$ channel remain interesting.   
\end{itemize}
}
{From the rich landscape of effects we just depicted, it is evident that the combination of measurements of $W$ mass in the classic $\ell+\met$ channel and the $\ellmetgamma$ channel can  provide complementary information to help distinguish various new physics beyond the SM. Adding more associated production channels can make the picture even richer and more informative, but we leave the study of other channels to future work.}  

{A comment is in order about the choice of models we considered in this work. We stress that the models described above are merely illustrative cases we chose to display the range of possible effects. Even  though each model has its merits addressing open issues of the SM (low-energy supersymmetry, origin of neutrino masses, existence of new forces), we chose these models for their simplicity and to pinpoint a specific effect in the $M_W$ measurements. There may be other possible BSM scenarios worth considering. We believe the models above are a good sampler of the range of effects that should be considered as possible new physics effects affecting $M_W$ measurements. }

\section{\texorpdfstring{$M_W$ fit in the $\ell+\met+\gamma$ channel}{M\_W fit in the ℓ+mET+γ channel} \label{sec:ell-gamma-met-measurement}}

The measurement of $M_W$ in the $\ell+\met+\gamma$ channel has never been discussed at hadron colliders, as the attention in the literature is   focused on total rate measurements. As such, there is no analysis strategy to follow from a previous measurement of $M_W$ in this channel from past experiments.  The development of a highly optimized measurement technique, possibly with an ad-hoc strategy to cope with the level of pile-up at HL-LHC, is left for future work. Here we discuss a simple strategy based on minimal modifications of the techniques presently used for the  $\ell + \met$ channel.

To demonstrate our proposed strategy, we generate both BSM and SM event samples at $\sqrt{s} = 13$~TeV with \mgfive\ v3.5.12~\cite{Alwall:2014hca}, showered with Pythia8~\cite{Bierlich:2022pfr}, and reconstructed with Delphes 3.5.1~\cite{deFavereau:2013fsa} using its default ATLAS card. For HL-LHC projection, we reuse the same $13$~TeV samples rather than regenerate at $14$~TeV, as our analysis will be concerned only with shapes. Indeed, the $\sim 10\%$ cross-section difference between the two collider energies enters in the $\chi^2$ (described below in   detail) only through the 
event yield $n_i$ in each bin, which in turn enters the 
variance of each bin  $\sigma_i^2 = n_i + (n_i\epsilon)^2$. The 10\% change in rate  is subdominant to the effect of varying the per-bin systematic controlled by $\epsilon$ that we shall consider. 

For the SM process, we generate an inclusive sample of $W \to l\nu_l$ for all the three flavors, and let Pythia handle $\tau$ decays, so that soft leptons from $\tau \to \mu\nu\nu$ and $\tau \to e\nu\nu$ are included as well. The $M_W$ dependence is built into the template through $40$ reweighting points covering $\Delta M_W \in {[-100,+100]}$~MeV around $\mWref  = {80.419}$~GeV{, with a linear extrapolation beyond this range}.

Each BSM is generated at one reference value $\theta_{\rm ref}$ of its coupling and rescaled analytically as
\begin{equation}
  \sigma_{\rm BSM}(\theta) = \left(\frac{\theta}{\theta_{\rm ref}}\right)^{p}\, \sigma_{\rm BSM}(\theta_{\rm ref}),
  \label{eq:bsm-rate}
\end{equation}
with $p = 1$ for $\theta=|U_{4\mu}|^2$ (heavy neutrino) and  signal strength $\theta=\mu$ (MSSM), and $p = 2$ for the gauge coupling $\theta=g_{Z'_B}$ ($Z'_B$) and the Yukawa $\theta=\lambda_{\mu\mu}$ (neutrinophilic-scalar).

 Starting from the current $M_W$ measurements phase-space we consider leptons that  satisfy $|\eta_\ell| < 2.4$ and a $p_T^\ell$ threshold.  Photons satisfy the default Delphes isolation. {The lepton isolation, with a cone of $\Delta R = 0.5$, also removes events with a photon close to the lepton, so that effectively $\Delta R(\gamma,\ell) > 0.5$ in our fit range.}  In the inclusive channel Eq.~(\ref{eq:pp-to-ellnu}),  the observable from which $M_W$ is extracted is the lepton transverse momentum $p_T^\ell$, the Jacobian peak of which is most sensitive to $M_W$.  To generalize this to the associated production final state $\ellmetgamma$, we use $p_T^\ell$ distributions, each for a specific  $\Delta R(\gamma,\ell)$ range. Thus, we effectively run a 2D analysis, studying  $p_T$ shapes for $\Delta R$ binned at edges
\begin{equation}
  \mathcal{E}_{\Delta R} = \{0.4,\; 0.8,\; 1.6,\; 2.5,\; \infty\}.
  \label{eq:dR-edges}
\end{equation}
{The first bin and second bin capture collinear FSR;} the larger  $\Delta R$ bins capture $\gamma$ from production and recoil.

For our study we assume the data to be matched with our SM simulation for a reference $M_W$, that we denote $\mWref$  and then we study the $\chi^2$ variation from templates predicted from SM and BSM as functions of the $W$ boson mass and BSM parameters.
We take as pseudo-data  the SM Asimov set, $n^{\rm obs}_i = n^{\rm SM}_i(\mWref)$ at the nominal mass, and the prediction at a point of the scan is the $M_W$-shifted SM template plus the BSM template rescaled by \cref{eq:bsm-rate},
\begin{equation}
  n^{\rm pred}_i(\Delta M_W, \theta_{\rm BSM}) = n^{\rm SM}_i(\mWref + \Delta M_W)
      + \left(\frac{\theta_{\rm BSM}}{\theta_{\rm ref}}\right)^{\!p}\, n^{\rm BSM}_i(\theta_{\rm ref}).
  \label{eq:n-pred}
\end{equation}

{The sum of $n_i^{\rm pred}$ gives the total number of events passing the selection. We rescale this prediction to match the total observed number of events by a factor $\alpha = \sum_i n_i^{\rm obs}/\sum_i n_i^{\rm pred}$. This rescaling reabsorbs possibly large disagreements between the predicted and the observed rates, e.g. due to luminosity uncertainty, which are in any case not informative on $M_W$.}

The shape-only $\chi^2$ runs over the $p_T^\ell$ bins of the $\ell + \met$ fit, or over the $p_T^\ell \times \Delta R(\gamma,\ell)$ cells of the $\ellmetgamma$ fit,
\begin{equation}
  \chi^2(\Delta M_W, \theta_{\rm BSM}) = \sum_i
      \frac{\big(\alpha\, n^{\rm pred}_i - n^{\rm obs}_i\big)^2}{\sigma_i^2},
      \qquad
      \sigma_i^2 = n^{\rm obs}_i + \big(n^{\rm obs}_i\, \epsilon\big)^2,
  \label{eq:chi2}
\end{equation}
where the per-bin uncertainty combines the Poisson statistical term with an uncorrelated systematic of relative size $\epsilon$. Both are built from the pseudo-data, so $\sigma_i$ stays fixed across the scan.
We adopted three values $\epsilon \in \{0.1\%,\, 0.5\%,\, 1.0\%\}$, spanning the per-bin precision reached in the recent CMS / ATLAS $M_W$ measurements. We take $\epsilon_{1D} = 0.5\%$ as reference motivated by the current performance of the experiments, while other $\epsilon$ values are included for display and comparison in Appendix~\ref{sec:app-epsilons}.  To compensate for the increased numbers of bins in the 2D $p_T^\ell \times \Delta R(\gamma,\ell)$  analysis, aiming to not overstate the power of the analysis with independent systematics on each bin, in the 2D fit of $\ell+\met+\gamma$ channel we use a rescaled systematic uncertainty,
\begin{equation}
  \epsilon_{2D} = \epsilon_{1D}\, \sqrt{k},
  \label{eq:eps-rescale}
\end{equation}
with $k = {4}$ being the number of $\Delta R$ bins ($\epsilon_{2D} {= 1\%}$ at $\epsilon_{1D} = 0.5\%$).  This rescaling ensures that the statistical and systematic uncertainty in the 2D binning and in the 1D analysis correspond roughly to the same physics assumption on the underlying cause of the uncertainty.

Confidence regions are set by the offset of the $\chi^2$ from its global minimum over the scanned plane,
\begin{equation}
  \Delta\chi^2(\Delta M_W, \theta_{\rm BSM}) = \chi^2(\Delta M_W, \theta_{\rm BSM}) - \chi^2_{\rm min},
      \qquad
      \chi^2_{\rm min} = \min_{\Delta M_W,\, \theta_{\rm BSM}} \chi^2 .
  \label{eq:delta-chi2}
\end{equation}
With Asimov pseudo-data the minimum sits at $\Delta M_W = 0$ and at the lower edge of the scanned $\theta_{\rm BSM}$ range, where $\alpha \to 1$ and $\chi^2 \to 0$.
The $68\%$ C.L. regions in $(\Delta M_W, \theta_{\rm BSM})$ are drawn at $\Delta\chi^2 = 2.30$, for two degrees of freedom; the alternative convention $\Delta\chi^2 = 1$ used in Ref.~\cite{Agashe:2024owh} differs by approximately a uniform $\sqrt{2.3} \simeq 1.52$ factor in the contour range.

For the combination of the $\ell+\mET$ and $\ellmetgamma$ channels,  the exclusion contour is obtained by summing the two $\chi^2$ grids on the common $(\Delta M_W, \theta_{\rm BSM})$ space,
\begin{equation}
  \chi^2_{\rm combined}(\Delta M_W, \theta_{\rm BSM}) = \chi^2_{\rm no\text{-}\gamma}(\Delta M_W, \theta_{\rm BSM}) + \chi^2_{\rm with\text{-}\gamma}(\Delta M_W, \theta_{\rm BSM})\,.
  \label{eq:chi2-combined}
\end{equation}
The two terms share the same fitting parameters, so a degeneracy in one can be broken by the other. Their statistical fluctuations are treated as uncorrelated. This is justified as a consequence of the small rate of  the photon-tagged subsample, which is $\lesssim 0.5\%$ of the inclusive one and therefore has negligible overlap with it.

\begin{figure}[t!]
    \centering
    \includegraphics[width=0.8\textwidth]{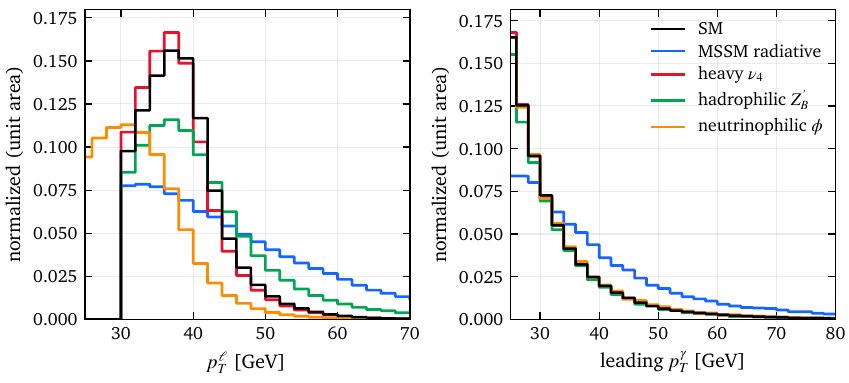}
   \caption{The normalized $p_T^\ell$ distribution of the $\ell+\mET$ channel (left panel) and $p_T^\gamma$ distribution of the $\ellmetgamma$ channel (right panel) at the HL-LHC for the SM and four BSM scenarios. The masses of $Z^\prime$, $\nu_4$ and $\phi$ are 10~GeV in both panels. The MSSM benchmark is defined in \Cref{tab:mssm-bench}.
   }
    \label{fig:Pt_l_gamma}
\end{figure}

\begin{figure}[t!]
    \centering
    \includegraphics[width=0.6\textwidth]{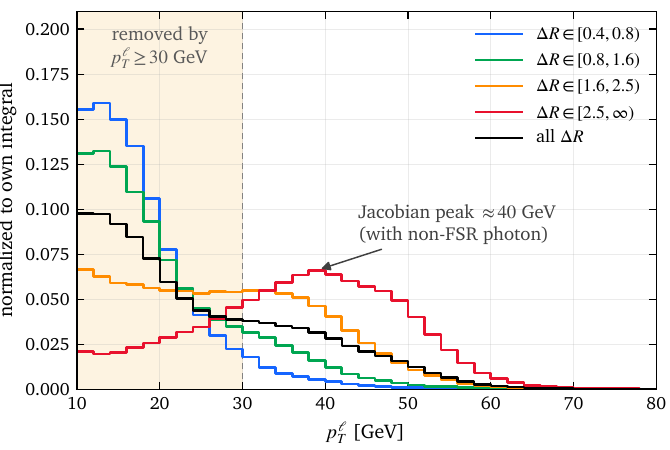}
    \caption{The normalized $p_T^\ell$ distribution of the SM $\ellmetgamma$ process for different $\Delta R(\gamma,\ell)$ bins as in Eq.~(\ref{eq:dR-edges}), with relaxed selection ($p_T^\ell > 10$~GeV, no $m_T$ cut), in 2~GeV bins. 
    } 
    \label{fig:fsr-peak-hidden}
\end{figure}

To understand the effect of each BSM scenario considered we display sample kinematic distributions in Figs.~\ref{fig:Pt_l_gamma} and \ref{fig:fsr-peak-hidden}.
The left panel of Fig.~\ref{fig:Pt_l_gamma} shows the $p_T^\ell$ distribution of the $\ell + \met$ channel from the SM (black) as well as those from four distinctive BSM scenarios. 
Three of the four BSM scenarios produce distinctive distortions to the $p_T^\ell$  distribution.  The MSSM cascade (\textcolor{plotBlue}{blue}, detailed in \Cref{sec:MSSM-model}) exhibits a hard-lepton tail. The neutrinophilic $\phi$ (\textcolor{plotOrange}{orange}, same model as in Ref.~\cite{Agashe:2023itp,Agashe:2024owh}) shifts the Jacobian peak downward, consistent with the invisible $\phi$ carrying away part of the lepton $p_T$. The $Z'_B$ (\textcolor{plotGreen}{green}, same model as in Ref.~\cite{Agashe:2023itp,Agashe:2024owh}) imprint is in-between. We highlight that a $\nu_4$ at $m_{\nu_4} = 10$~GeV (\textcolor{plotRed}{red}, same model as in Ref.~\cite{Agashe:2023itp,Agashe:2024owh}) is nearly indistinguishable from SM.

The right panel of Fig.~\ref{fig:Pt_l_gamma} shows the normalized $p_T^\gamma$ distribution of the $\ellmetgamma$ channel. 
The $p_T^\gamma$ distributions for the $\nu_4$, $Z'_B$, and $\phi$ cases overlap that of the SM, since their photons come from QED radiation off charged partons or from jet-$\gamma$ fakes, similar to the SM process. The normalized distribution for the MSSM cascade photon (blue), instead, is much harder, extending beyond $40$~GeV, tracking the $\Delta m_{\tilde\chi} \sim 60$~GeV mass splitting of $\tilde\chi_2^0 \to \tilde\chi_1^0 \gamma$ for the MSSM spectrum we chose for the study.

\begin{table}[t!]
    \centering
    \begin{tabular}{lccccc}
        \toprule
        Cut set & $p_T^\ell$ [GeV] & $\met$ [GeV] & $m_T$ [GeV] & $u_T$ [GeV] & $p_T^\gamma$ [GeV] \\
        \midrule
        ``anomalous-decay'' & $\geq 20$ & $\geq 20$ & $\geq 40$ & $\leq 30$ & $\geq 20$ \\
        ``ATLAS''  & $\geq 30$ & $\geq 30$ & $\geq 60$ & $\leq 30$ & $\geq 20$ \\
        \bottomrule
    \end{tabular}
    \caption{Selection requirements for the {two} cut sets used in this analysis. $m_T$ and $u_T$ are defined in the text. The $p_T^\gamma$ cut applies only to the $\ellmetgamma$ channel. Lepton and photon $|\eta|$ acceptance is $|\eta| < 2.4$ throughout. 
    {When the ``ATLAS'' selection is applied to the process $\ell+\met$, no photon requirement is applied.}
    }
    \label{tab:cuts}
\end{table}

Inspired by these features, we define {two} cut sets for later use in the analysis of the various models, as collected in Table~\ref{tab:cuts}. Other than $p_T^\ell$, $\met$ and $p_T^\gamma$, 
two other variables enter the selection. The first is the recoil $\vec{u}_T$, that is the vector sum of the transverse momenta of all reconstructed objects other than the lepton,
\begin{equation}
  \vec{u}_T = \sum_{i \neq \ell} \vec{p}_T^{\,i} = -\left( \vec{p}_T^{\,\ell} + \vec{p}_T^{\,\rm miss} \right)\,.
  \label{eq:uT}
\end{equation}
We cut on its magnitude $u_T = |\vec{u}_T|$. In the $\ell + \met$ channel the recoil is hadronic, and $u_T \leq 30$~GeV is used in the $M_W$ measurements to suppress multijet background and to avoid the region in which the $W$ transverse-momentum spectrum is least well modeled.  In the $\ellmetgamma$ channel the photon contributes to $u_T$ as well, and the $u_T$ cut still limits the transverse momentum of the $\ell + \met$ system.

We also use the transverse mass of the lepton and the missing transverse momentum 
\begin{equation}
  m_T = \sqrt{2\, p_T^\ell\, \met \left( 1 - \cos \Delta\phi_{\ell,\met} \right)} ,
  \label{eq:mT}
\end{equation}
with $\Delta\phi_{\ell,\met}$ being the azimuthal separation between the two.  

The selection named ``ATLAS'' reproduces the ATLAS $M_W$ cuts; ``anomalous-decay'' is the relaxed-lepton variant of ``ATLAS'', which we shall use to be more sensitive to BSM in $W$ decay in the neutrinophilic $\phi$ model.   For both the ``anomalous-decay''  and ``ATLAS'' cuts, a  threshold of $p_T^\gamma \geq 20$~GeV is used as a baseline object-identification requirement near full reconstruction efficiency.

Fig.~\ref{fig:fsr-peak-hidden} shows the normalized $p_T^\ell$ distribution of the SM $\ellmetgamma$ process for different $\Delta R(\gamma,\ell)$ bins as in Eq.~\eqref{eq:dR-edges}.  For display purposes, in this plot we applied a  relaxed selection ($p_T^\ell > 10$~GeV, no $m_T$ cut). 
For the $p_T^\ell \geq 30$~GeV cut (gray dashed line), the collinear-FSR events ($\Delta R < 1.6$) mostly fail selection because their FSR-recoiled lepton is too soft.
In the large-$\Delta R$ events the photon is unlikely to be radiated by the lepton, so they retain the $W$ Jacobian peak near $p_T^\ell \sim 40$~GeV, which survives the cut. This plot shows that binning in $\Delta R$ is very useful, as it separates two physically distinct regimes that would otherwise wash into one another in the inclusive $\ellmetgamma$ template.

\section{The MSSM benchmark \label{sec:MSSM-model}}

We consider the compressed regime where the lightest neutralino $\tilde\chi_1^0$ is Bino-like and the next-to-lightest $\tilde\chi_2^0$, and the lightest chargino $\tilde\chi_1^\pm$, are Wino-like, with a mass splitting below the gauge boson thresholds,
\begin{equation}
  \Delta m_{\tilde\chi} \equiv m_{\tilde\chi_2^0} - m_{\tilde\chi_1^0} \;<\; M_W,\, M_Z.
  \label{eq:mssm-compressed}
\end{equation}
The three-body decay of $\tilde\chi_2^0 \to \tilde\chi_1^0 V^* \to \tilde\chi_1^0 f \bar{f}^\prime$ ($V = W,Z$) proceeds only through an off-shell vector. Loop-induced radiative decay $\tilde\chi_2^0 \to \tilde\chi_1^0 \gamma$, dominated by sfermion loops, in our benchmark by the stop loop, could be competitive with a branching fraction of $\mathcal{O}(10$--$50)\%$, depending on the Bino/Wino composition and $\Delta m_{\tilde\chi}$. This is the ``Bino dark matter with radiative NLSP decay'' corner of the pMSSM~\cite{Berger:2008cq,ATLAS:2024qmx,CMS-PAS-SUS-24-004}.

Table~\ref{tab:mssm-bench} presents one benchmark point with ${\BR(\tilde\chi_2^0 \to \tilde\chi_1^0 \gamma)}=41.4\%$, generated with SPheno~v4.0.7~\cite{Porod:2003um,Porod:2011nf}\footnote{Earlier SPheno releases (up to and including v4.0.6) computed the radiative neutralino partial width $\Gamma(\tilde\chi_2^0 \to \tilde\chi_1^0\,\gamma)$ with an error that underestimated the scalar loop contributions; the tree-level partial widths were unaffected. The issue was identified and reported by one of us (XW), and W.~Porod patched it in v4.0.7. All numbers in this work use the v4.0.7 output.}. The Bino-Wino splitting is $\Delta m_{\tilde\chi} \approx 60$~GeV, well below $M_W$ and $M_Z$; the chargino sits next to $\tilde\chi_2^0$ at $156$~GeV; the rest of the mass parameters (Higgsinos, sleptons, squarks, gluino) are close to 10 TeV, with the exception of the third generation squark masses and left-right mixing, which is chosen to provide a Higgs mass of $m_h = 125.3$~GeV. 
The masses of the two stops  $\tilde t_{1,2}$ are $2.34$~TeV and $6.07$~TeV, consistent with the current LHC search bounds.
We set $\mu = 10$~TeV so that $\tilde\chi_{1,2}^0$ are clean Bino--Wino admixtures with the Higgsino fraction  below $10^{-4}$. We also set $m_A$ to be 10 TeV to decouple the extended Higgs sector entirely.  
 $\tan\beta=8$ is  chosen to satisfy the Higgs mass constraints. The radiative branching fraction has very weak dependence on $\tan\beta$, but depends sensitively on the masses of the stops.  Heavier stop masses lead to much suppressed radiative decay branching fraction.  The competing three-body modes $\tilde\chi_2^0 \to \tilde\chi_1^0 f \bar f$  remain comparable to the loop-induced radiative decay given the heavy sfermion masses of 10 TeV, the suppressed $Z\tilde\chi_2^0\tilde\chi_1^0$, as well as the three-body phase space. 

\begin{table}[tbp]
    \centering
    \small
    \begin{tabular}{lcc}
        \toprule
        \multicolumn{3}{l}{\textbf{pMSSM input parameters (SPheno~v4.0.7)}} \\
        \midrule
        input scale $Q$                          & \multicolumn{2}{c}{{$4$ TeV}}       \\
        $M_1$            (bino mass)             & \multicolumn{2}{c}{{$97.3$ GeV}}    \\
        $M_2$            (wino mass)             & \multicolumn{2}{c}{{$-131.5$ GeV}}  \\
        $M_3$            (gluino mass)           & \multicolumn{2}{c}{{$10$ TeV}}      \\
        $\mu$            (Higgsino mass)         & \multicolumn{2}{c}{{$10$ TeV}}      \\
        $m_A$            (CP-odd Higgs)          & \multicolumn{2}{c}{{$10$ TeV}}       \\
        $\tan\beta$      (at $m_Z$)              & \multicolumn{2}{c}{{$8.40$}}        \\
        $M_{L,ii},\, M_{E,ii}$ (slepton soft)    & \multicolumn{2}{c}{$10$ TeV ($i=1,2,3$)} \\
        $M_{Q,11/22},\, M_{U,11/22},\, M_{D,11/22}$, {$M_{D,33}$} (squark soft) & \multicolumn{2}{c}{$10$ TeV} \\
        $M_{Q,33}$       (3rd-gen squark doublet) & \multicolumn{2}{c}{{$6.2$ TeV}}    \\
        $M_{U,33}$       (right stop)            & \multicolumn{2}{c}{{$2.875$ TeV}}     \\
        $A_t$, $A_b$, $A_\tau$                   & \multicolumn{2}{c}{{$-11.0$, $0$, $0$ TeV}} \\
        \midrule
        \multicolumn{3}{l}{\textbf{Resulting electroweakino masses}} \\
        \midrule
        $\tilde\chi_1^0$ (LSP, bino-like)        & \multicolumn{2}{c}{$96$ GeV}  \\
        $\tilde\chi_2^0$ (NLSP, wino-like)       & \multicolumn{2}{c}{$156$ GeV} \\
        $\tilde\chi_1^\pm$ (wino-like)           & \multicolumn{2}{c}{$156$ GeV} \\
        $\Delta m_{\tilde\chi} \equiv m_{\tilde\chi_2^0} - m_{\tilde\chi_1^0}$ & \multicolumn{2}{c}{$60$ GeV} \\
        $\Gamma_{\tilde\chi_2^0}^{\rm tot}$ (total width) & \multicolumn{2}{c}{{$1.84 \times 10^{-12}$ GeV}} \\
        \midrule
        \multicolumn{3}{l}{\textbf{{Resulting heavy spectrum}}} \\
        \midrule
        $m_h$                                    & \multicolumn{2}{c}{{$125.3$ GeV}}   \\
        $m_{\tilde t_1}$, $m_{\tilde t_2}$       & \multicolumn{2}{c}{{$2.34$, $6.07$ TeV}} \\
        $m_{\tilde b_1}$                         & \multicolumn{2}{c}{{$6.06$ TeV}}    \\
        $m_{\tilde g}$                           & \multicolumn{2}{c}{{$10.1$ TeV}}    \\
        $m_{\tilde\chi_{3,4}^0},\, m_{\tilde\chi_2^\pm}$ (higgsino) & \multicolumn{2}{c}{{$9.96$ TeV}} \\
        sleptons, 1st/2nd-gen squarks            & \multicolumn{2}{c}{{$\approx 10$ TeV}} \\
        \midrule
        \multicolumn{3}{l}{\textbf{Branching ratios}} \\
        \midrule
        $\tilde\chi_2^0 \to \tilde\chi_1^0\, \gamma$             & {$0.414$}  & (radiative; signal) \\
        $\tilde\chi_2^0 \to \tilde\chi_1^0\, q\bar q\,(q\neq b)$ & {$0.348$}  & {(dominant three-body)} \\
        $\tilde\chi_2^0 \to \tilde\chi_1^0\, b\bar b$            & {$0.206$}  & \\
        $\tilde\chi_2^0 \to \tilde\chi_1^0\, \ell^+\ell^-$       & {$0.031$}  & (sum over $e,\mu,\tau$) \\
        $\tilde\chi_2^0 \to \tilde\chi_1^0\, \nu\bar\nu$         & {$0.0016$} & (sum over 3 flavors) \\
        $\tilde\chi_1^\pm \to \tilde\chi_1^0\, \ell^\pm\nu$      & $0.111$ & (per lepton flavor) \\
        $\tilde\chi_1^\pm \to \tilde\chi_1^0\, q\bar q^\prime$   & $0.667$ & (sum over light quarks) \\
        \bottomrule
    \end{tabular}
    \caption{pMSSM input parameters, resulting mass spectrum, and  branching ratios of $\tilde\chi_2^0$ and $\tilde\chi_1^\pm$, computed with SPheno~v4.0.7. 
    {The spectrum files for this point are attached to this publication \cite{spectrum-files}.} }
    \label{tab:mssm-bench}
\end{table}

The dominant source of $\ellmetgamma$ signature is 
\begin{equation}
pp \to \tilde\chi_2^0 \tilde\chi_1^\pm, \ {\rm with}\ 
  \tilde\chi_2^0 \to \tilde\chi_1^0 \gamma \ {\rm and}\ \tilde\chi_1^\pm \to \tilde\chi_1^0 \ell^\pm \nu.
  \label{eq:radiative-decay}
\end{equation} 
We also considered two additional processes: $\tilde\chi_2^0 \tilde\chi_1^\pm,$ with non-radiative $\tilde\chi_2^0$ decays, and chargino
pair production $pp \to \tilde\chi_1^+ \tilde\chi_1^-.$
The chargino decays entirely through an off-shell $W$, either leptonically or to $q\bar q^\prime$, and the non-radiative $\tilde\chi_2^0$ decays are mostly to $q\bar q$ and $b\bar b$. All branching ratios are listed in \Cref{tab:mssm-bench}, and we include all decay combinations with at least one charged lepton.
 Neither  process has a photon in the hard final state. Under a photon tag they survive only
through lepton FSR or a jet faking a photon. Both processes contribute to the $\ell + \met$ sample. All these electroweakino productions are generated at LO with \mgfive.

The recent ATLAS Run~2 statistical combination of electroweakino searches~\cite{ATLAS:2024qmx} covers many final states, among which multi-lepton, $\tau$-rich, $b$-rich final states are possibly sensitive to this scenario.   However, $\ellmetgamma$ from a radiative neutralino decay has not been utilized as an electroweakino search channel. The compressed-spectrum pMSSM corner with sizable $\BR(\tilde\chi_2^0 \to \tilde\chi_1^0\,\gamma)$ is therefore not excluded by the ATLAS Run~2 searches. For a check we ran the SLHA point corresponding to our benchmark of \Cref{tab:mssm-bench} through SModelS~3.1.1~\cite{Kraml:2013mwa,Altakach:2024jwk}, which yields no excluding result in any of its implemented LHC searches.

\section{Combined Analyses \label{sec:combined-analysis}}

As discussed above, different BSM models can affect the $\ell+\met$ channel and the $\ellmetgamma$ channel in qualitatively different ways. Moreover, even within the same model, different choices of BSM parameters can change the relative impact on the two channels. In this section, we  combine the analyses of both final states for each BSM model. The following subsections present the results for each benchmark BSM model and assess the complementarity of the two channels.

\subsection{Heavy neutrino \label{sec:heavy-neutrino}}

 \begin{figure}[t!]
     \centering
     \includegraphics[width=0.95\linewidth]{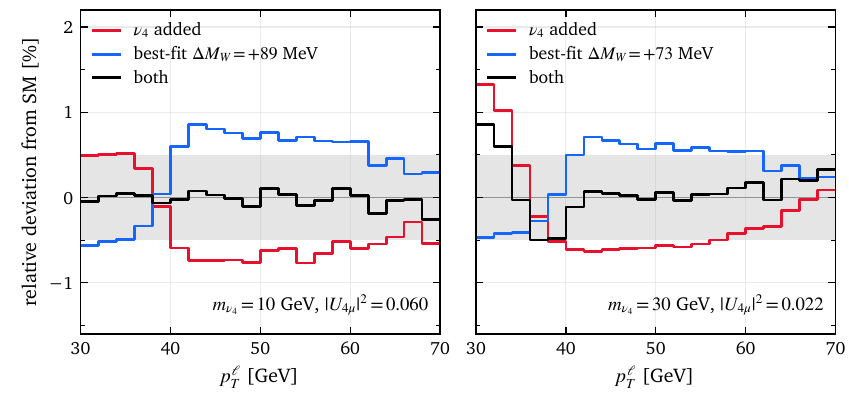}
     \caption{ Relative change of the bin count from the SM at the  $\mWref$, adding the BSM contribution from $m_{\nu_4}$=10~GeV  and SM for shifted $M_W=\mWref + 89 \text{ MeV}$ (left panel);  $m_{\nu_4}=30$~GeV and $M_W=\mWref + 73 \text{ MeV}$ (right panel).  } 
     \label{fig:deltaMW-nu-degeneracy}
 \end{figure}

 \begin{figure}[t!]
     \centering
     \includegraphics[width=0.95\linewidth]{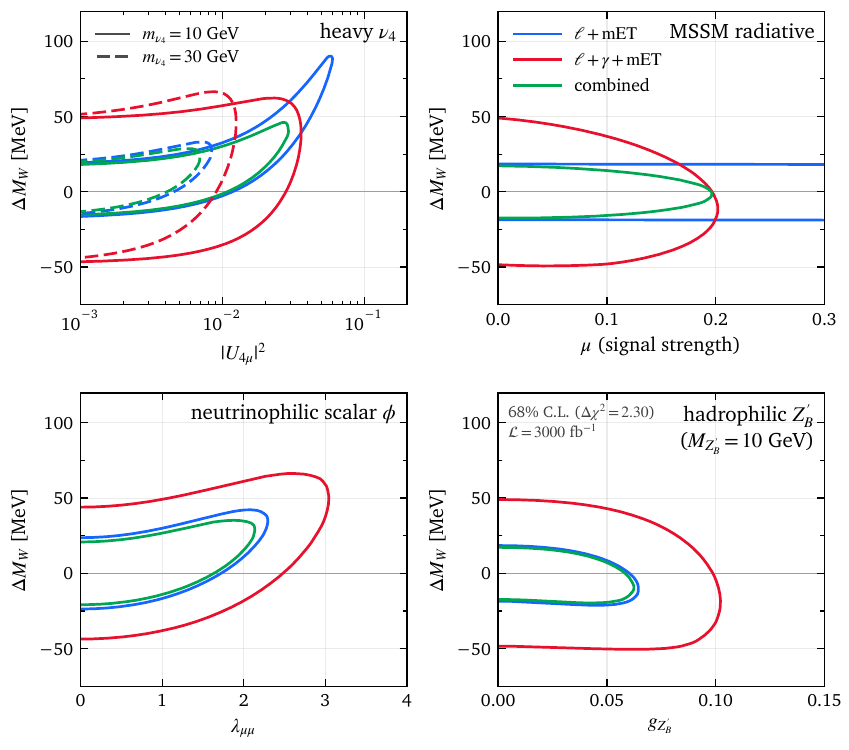}
     \caption{Sensitivity of $pp\to \ell +\met$ and $pp\to \ellmetgamma$ for different benchmark BSM models. Blue: $\ell+\met$ channel, 1D fit in $p_T^\ell$. Red: $\ellmetgamma$ channel, 2D fit in $p_T^\ell \times \Delta R(\gamma,\ell)$ with the rescaled systematic $\epsilon_{2D} = \epsilon_{1D}\sqrt{k}$ of Eq.~\eqref{eq:eps-rescale}. Green: combined $\chi^2$ from Eq.~\eqref{eq:chi2-combined}. All curves at 2-dof $68\%$ C.L. ($\Delta\chi^2 = 2.30$), $\mathcal{L} = 3000$~fb$^{-1}$, $\epsilon_{1D} = 0.5\%$.   
     }
     \label{fig:deltaMW-vs-mu}
 \end{figure}

In the heavy-neutrino model, the  $W$ boson can decay to a stable invisible $\nu_4$: $W \to \mu \nu_4$, with the decay rate to leptons of the $i$-th family proportional to the mixing $|U_{4i}|^2$.  For simplicity we have set  $U_{4e}= U_{4\tau} = 0$ so that the new-physics channel only affects the $\mu$ channel with partial width proportional to $|U_{4\mu}|^2$. 

Due to energy carried by the massive $\nu_4$, there is a shift of the lepton Jacobian peak compared to SM decays of $W$ to massless neutrinos. The reduced charged lepton energy results in an effective shift in the $M_W$ value: 
\begin{equation}
  \Delta M_W^{\rm eff} \propto - M_W \left(\frac{m_{\nu_4}}{M_W}\right)^2
  \label{eq:dmw-heavyN}
\end{equation}
in the fraction of the sample involving $\nu_4$, which is a fraction of order $|U_{4\mu}|^2$ of the sample.
Diluted by $|U_{4\mu}|^2$, we expect a shift in $M_W$ comparable in size to the systematic experimental uncertainties for $\nu_4$ as light as 10~GeV with $|U_{4\mu}|^2 \sim 10^{-2}$. Indeed, one can see in Fig.~\ref{fig:deltaMW-nu-degeneracy} that a 10~GeV $\nu_4$ produces deviations with respect  to the SM at the reference $W$ mass that are of the order of 0.5\% or below on the entire spectrum of lepton  $p_T$.  A similar change, but in opposite direction, can be obtained from a shift in $M_W$, ending up with a net zero shape change if a BSM contribution is injected on a shifted $M_W$ template. 
The above result displays the possible degeneracy of shifts in $M_W$ and new physics effects on the measured spectra. The right panel of  Fig.~\ref{fig:deltaMW-nu-degeneracy} shows the same effect for a different mass, $m_{\nu_4}=30$~GeV, in which the SM best fit value does not fully compensate the new physics shift.  These two examples display the importance of   scanning the parameter space of the BSM models and not simply checking a small set of benchmarks.
   To avoid such degeneracy and obtain tighter constraints  on the entire BSM parameter space, as well as a more robust $M_W$ measurement, we study the effect of $\nu_4$ on the $\ell+\met+\gamma$ channel.

We have used the ``ATLAS'' cut set (Table~\ref{tab:cuts}) so that the $\ell + \met$ channel is a direct cross-check of the experimental $M_W$ measurement.  The ATLAS thresholds also remove most of the soft muons from $W\to\tau\nu$ with $\tau\to\mu\nu\nu$, so our results depend only weakly on the $\tau$ contribution. 

For the HL-LHC with an integrated luminosity of 3000 ${\rm fb}^{-1}$ and $\epsilon_{1D} = 0.5\%$, the 68\% C.L. contours in the $|U_{4\mu}|^2$ vs. $\Delta M_W$ plane  are shown in {the upper-left panel of Fig.~\ref{fig:deltaMW-vs-mu}}.  For $m_{\nu_4} = 10$~GeV (solid curves), the  contour for 68\% C.L. of the 1D fit of $\ell+\met$ channel (blue curve) projects on $|U_{4\mu}|^2 \leq 0.060$ and  $\Delta M_W$ in the asymmetric interval $[-18, +91]$~MeV.\footnote{{ Here and in the following, the quoted intervals are projections of the 2-dof 68\% C.L. regions ($\Delta\chi^2 = 2.30$) onto each axis. They correspond to 1-dof intervals at $\Delta\chi^2 = 2.30$, i.e.\ about $1.5\sigma$ ($\simeq 87\%$ C.L.). The 1-dof $1\sigma$ intervals ($\Delta\chi^2 = 1$) are smaller roughly by a factor of about $\sqrt{2.30}\simeq 1.5$, exactly so for a quadratic $\chi^2$.}} {The long positive tail that makes the $M_W$ interval asymmetric traces a BSM--$\Delta M_W$ degeneracy observed in Fig.~\ref{fig:deltaMW-nu-degeneracy}.}
The 2D fit of $\ellmetgamma$  channel (red curve) gives {$|U_{4\mu}|^2 \leq {0.036}$} with $\Delta M_W \in {[-47, +62]}$~MeV. The combination through the combined $\chi^2$ (green curve) yields a tighter bound, {$|U_{4\mu}|^2 \leq {0.030}$ with $\Delta M_W \in {[-17, +46]}$~MeV, a factor of two tighter than the $\ell+\met$ channel alone and about $17\%$ tighter than the $\ellmetgamma$ channel alone.} 

For  $m_{\nu_4} = 30$~GeV, the 68\% C.L. contour gets tighter, but the photon channel adds little information. Indeed, we get $|U_{4\mu}|^2 \leq 0.0085$ from the inclusive $\ell+\met$, and a looser $\leq 0.013$ from $\ellmetgamma$. The combination is $|U_{4\mu}|^2 \leq {0.0070}$, about {$17\%$} tighter than the $\ell+\met$ channel alone. Note that the {$\ell+\met$} limit on $|U_{4\mu}|^2$ is improved by a factor of 7, compared to the $m_{\nu_4} = 10$~GeV case.

The two benchmarks in {the upper-left panel of Fig.~\ref{fig:deltaMW-vs-mu}} show that varying a single parameter within the same BSM model, the heavy-neutrino mass, can determine the presence of blind directions in a single measurement and the information gained by adding the photon channel. A wide set of BSM hypotheses needs to be tested to ensure the robustness of $M_W$ measurements. This example illustrates that the combination of two channels for two distinct $M_W$ measurements can be sensitive to a much larger set of BSM scenarios.

\subsection{MSSM\label{sec:MSSM-combined}}

{For the MSSM benchmark point we discussed in \Cref{sec:MSSM-model}, a precision-$M_W$ analysis of $\ell + \met$ is expected not to be sensitive to the BSM contribution.  This is because the phase space accessible to the lepton of $\tilde\chi_1^\pm \to \tilde\chi_1^0 \ell^\pm \nu$ is set by $|m_{\tilde\chi_1^\pm} - m_{\tilde\chi_1^0}| \approx 60$~GeV through an off-shell $W^*$.   The prompt lepton is soft compared to the typical lepton from an 80~GeV $W$ boson. With detector effects included, only a small fraction of the leptons from the chargino decay lands in the ATLAS $p_T^\ell \geq 30$~GeV window. In addition to this kinematic effect, one needs to account for a small branching fraction of about 20\% of the $W^*$ decays that gives $\ell=e \textrm{ or } \mu$. This is different from the slepton case we studied in \cite{Agashe:2023itp,Agashe:2024owh}, where 100\% of the selectrons and smuons gave $\ell+\met$ final state.}

{The benchmark point, instead, is much more promising in the $\ellmetgamma$ final state, because it has an $\mathcal{O}(1)$ branching ratio to produce an energetic photon from $\tilde{\chi}_2^0$ decay. The cascade photon from Eq.~(\ref{eq:radiative-decay}) carries {most of $\Delta m_{\tilde\chi}$, about $48$~GeV in the $\tilde\chi_2^0$ rest frame, and after our selection has a typical $p_T^\gamma$ of 30--40~GeV}, comfortably above the typical photon threshold {of} the experiments.  Furthermore, its angular distribution relative to the lepton carries a distinctive BSM shape, as reflected in the 2D fit {that we discuss below.}}

For the  $\ellmetgamma$ final state, the dominant contribution is the  electroweakino pair production $pp \to \tilde\chi_2^0 \tilde\chi_1^\pm $, 
with the radiative decay  of $\tilde\chi_2^0 \to \tilde\chi_1^0 \gamma$ and $\tilde\chi_1^\pm \to \tilde\chi_1^0 \ell \nu$. 
For the $\ell + \met$ signal, the dominant processes are $\tilde\chi_1^+ \tilde\chi_1^-$  and $\tilde\chi_2^0 \tilde\chi_1^\pm$, as described in \cref{sec:MSSM-model}.  We parametrize the rate by a signal-strength multiplier $\mu=\sigma_{\rm BSM}/\sigma_{\rm ref}$.  
{We take $\sigma_{\rm ref}$ as the LO result from \mgfive\, MSSM model with the spectrum described in \Cref{sec:MSSM-model} and publicly available on \cite{spectrum-files}. } {At $\sqrt{s}=13$~TeV the production cross sections are $3.62$~pb for $\tilde\chi_2^0\tilde\chi_1^\pm$ and $1.81$~pb for $\tilde\chi_1^+\tilde\chi_1^-$, and $\mu$ rescales both. Including the branching ratios $\tilde\chi_2^0\to\tilde\chi_1^0\gamma$ and $\tilde\chi_1^\pm\to\tilde\chi_1^0 l\nu$ with $l=e,\mu,\tau$ results in a signal cross section of $0.50$~pb before cuts.} 
{We use the ``ATLAS'' selection defined in Table~\ref{tab:cuts} in both channels.}\footnote{Similar results can be obtained for harder photon transverse momentum cut. Under such selection the signal would be  purer, which might help to confirm the BSM origin of the signal, especially in presence of systematic uncertainty. We found a good compromise would be hardening the selection to $p_T^\gamma>30$~GeV, but we do not pursue this selection strategy here, as its utility  depends on the experimental conditions.} 

The 68\% C.L. contour in $\mu$ vs. $\Delta M_W$ is shown in the upper-right panel of Fig.~\ref{fig:deltaMW-vs-mu}. While the 1D fit to $\ell +\met$ signal bounds $\Delta M_W \in [-20, +18]$~MeV, the constraints on the signal strength are very  loose: {$\mu \leq 9.3$}.  The prompt lepton from $W^* \to \ell\nu$  is too soft to populate the ATLAS $p_T^\ell$ window after detector smearing, leaving the $\ell + \met$ shape essentially unchanged. The 2D fit to the $\ellmetgamma$ channel imposes a much tighter constraint on $\mu$:  {$\mu \leq {0.20}$} joint with {$\Delta M_W \in {[-49, +49]}$~MeV}, resulting in tighter bounds on both $\mu$ and $\Delta M_W$ when both channels are considered.

{We conclude that the $\ellmetgamma$ final state has a strong sensitivity for the subspace of the MSSM parameter space in which radiative decays are abundant.  We stress that the phase space for photon and leptons in these scenarios of MSSM  naturally overlaps with the phase space used in measurements of SM properties in the tens to hundreds of GeV. The reason is that for $\tilde\chi_2^0 \to \tilde\chi_1^0 \gamma$ to have sizable rate, it must not compete with two-body decays such as $\tilde\chi_2^0 \to Z \tilde\chi_1^0$ and $\tilde\chi_1^\pm \to W^\pm \tilde\chi_1^0$. This requires electroweakino mass splittings below $M_W$, thus rendering the exploration of MSSM radiative decays a very natural BSM target in the context of measurement of SM properties.}

{From the above discussion, it is not a surprise that the summary of final states used in the ATLAS pMSSM Run~2 analysis in Table~5 of Ref.~\cite{ATLAS:2024qmx} does not include photon final states. We advocate for a broader set of inputs to be included in these combined analyses for SUSY, considering precision measurements at the LHC as a prime source of information for these corners of the MSSM parameter space.}

\subsection{Neutrinophilic scalar \label{sec:neutrinophilic-combo}}

{The neutrinophilic-scalar benchmark has been introduced in our earlier work \cite{Agashe:2024owh}. The BSM interactions introduce a scalar $\phi$ coupled exclusively to neutrinos, which, for simplicity, we take to be flavor-specific to the muon neutrino through a $\bar\nu_\mu \nu_\mu \phi$ vertex with coupling strength $\lambda_{\mu\mu}$.} This interaction enables a three-body leptonic $W$ decay  
$$W \to \mu\, \nu_\mu^* \to \mu\, \nu_\mu\, \phi, $$
resulting in the same $\ell + \met$ signal for an invisible $\phi$  (or $\phi \to \nu_\mu \bar\nu_\mu$).   The new physics contribution to the $\ell+\met$ signal is proportional to $\lambda_{\mu\mu}^2$. 
To increase the sensitivity to this model, in view of the features expected with less energy available for the charged lepton due to the three-body $W$ decay and the mass of $\phi$, we have used the relaxed lepton selection of the ``anomalous-decay'' row of Table~\ref{tab:cuts}.   

The 68\% C.L. contour in $\lambda_{\mu\mu}$ vs. $\Delta M_W$ is shown in the {lower-left panel of Fig.~\ref{fig:deltaMW-vs-mu}}.  The 1D fit to the $\ell + \met$ channel provides {tighter} bounds of $\lambda_{\mu\mu} \leq 2.29$ with $\Delta M_W \in [-24, +42]$~MeV, compared to the 2D fit to the $\ellmetgamma$ channel: {$\lambda_{\mu\mu} \leq {3.04}$} with $\Delta M_W \in {[-44, +67]}$~MeV. The loose bounds from the $\ellmetgamma$ channel are due to the suppressed $\gamma$-emission cross section: about $300\times$ smaller than the inclusive $W$ rate, and more than $1000\times$ after our selection.  In addition, the soft-$\mu$ kinematics driving the $\ell+\met$  sensitivity are partly washed out by the additional photon recoil.
{The combined bound is mostly driven by the $\ell + \met$ channel. Even if it has a larger measurement uncertainty, the result in the $\ell+\met+\gamma$ can be a useful test of a mild shift in the $\ell+\met$ channel.}

\subsection{\texorpdfstring{Hadrophilic $Z'_B$}{Hadrophilic Z′\_B} \label{sec:hadrophilic-combo}}

{The hadrophilic $Z'_B$ benchmark has been introduced in our earlier work \cite{Agashe:2024owh}. It can modify $\ell+\met$ signal by adding a new $W$ production process. A baryon-number gauge boson $Z'_B$ of mass $M_{Z'_B} = 10$~GeV is radiated from the initial-state quarks via $pp \to W Z'_B$. The contribution to the signal process is proportional to $g_{Z'_B}^2$ and is expected to give a  $p_T^\ell$ spectrum  distortion due to the $W$ recoiling against the $Z'_B$.}

We take the $Z'_B$ to be invisible inside the detector. A refined analysis of a concrete model might include further interactions and in any case a proper decay length calculation should be considered.
We consider all three lepton flavor decays of $W$. We use the ``ATLAS'' row of Table~\ref{tab:cuts} for the event selection, as we found it performs better than the soft ``anomalous-decay'' alternative.

The 68\% C.L. contour in $g_{Z'_B}$ vs. $\Delta M_W$ plane is shown in the {lower-right panel of Fig.~\ref{fig:deltaMW-vs-mu}}. Similar to the neutrinophilic case,  the $\ell+\met$ channel provides the most stringent bound of the two channels under consideration. The joint constraint is  $g_{Z'_B} \leq 0.065$ with $\Delta M_W \in [-21, +18]$~MeV.  In comparison, the bounds from the $\ellmetgamma$ channel are {looser: $g_{Z'_B} \leq {0.102}$} with {$\Delta M_W \in {[-50, +49]}$~MeV}.  The combined result nearly overlaps  with that of the $\ell+\met$ channel, with only a small improvement from the $\ellmetgamma$ channel of $g_{Z'_B} \leq 0.062$. {As for the neutrinophilic case, even if it has a larger measurement uncertainty, the result in the  $\ell+\met+\gamma$ channel can be a useful test of a mild shift in the $\ell+\met$ channel. }

\section{Conclusions and Outlook \label{sec:conclusions-and-outlook}}

In this paper, we studied the joint distribution of $p_T^\ell$ and $\Delta R(\gamma,\ell)$ in the $\ellmetgamma$ channel at the HL-LHC as a means of determining $M_W$  and probing BSM physics. Owing to its complementarity with the inclusive $\ell+\met$ channel, the photon channel can help diagnose the origins of different patterns of agreement and tension within the full set of $M_W$ determinations, comprising the direct measurements and the indirect determination from the SM electroweak precision fit. Building on our earlier work~\cite{Agashe:2023itp,Agashe:2024owh}, we fitted the spectra in both channels while allowing $M_W$ and the signal strength or coupling associated with each BSM hypothesis to vary simultaneously. The two channels can respond very differently to BSM contributions. For example, the MSSM benchmark with radiative neutralino decay described in \Cref{sec:MSSM-combined} is probed much more effectively in the $\ellmetgamma$ channel, while the inclusive $\ell+\met$ channel has little sensitivity. 
{Including this final state, which has not yet been considered in electroweakino searches~\cite{ATLAS:2024qmx}, could significantly strengthen constraints on electroweakino spectra with mass splittings below $M_W$.}

{We also identified models that produce a sizable BSM contribution to the $\ell+\met$ channel but are difficult to distinguish from a shift in $M_W$. If the spectral distortion produced by a BSM contribution can be compensated by a shift in $M_W$, the new physics may remain undetected, with its effects absorbed into either the fitted value of $M_W$ or the nuisance parameters of the likelihood~\cite{CMS:2024lrd,Tackmann:2024kci}. Alternatively, the uncertainty assigned to $M_W$ may need to be enlarged to reconcile the measurements.
{The 10~GeV  $\nu_4$ benchmark discussed in \Cref{sec:heavy-neutrino} provides a concrete example of this degeneracy involving light new physics produced in $W$ decays, in contrast to cases in which the effects of heavy new physics are absorbed into PDF fits~\cite{Carrazza:2019sec,Hammou:2023heg,Greljo:2021kvv,Cole:2026eex}.}} More generally, BSM contributions that mimic a shift in $M_W$ cannot be disentangled using the $\ell+\met$ channel alone. Adding the $\ellmetgamma$ channel can lift such degeneracies, as for the 10~GeV $\nu_4$. Combining channels that respond differently to new physics therefore makes the extracted $M_W$ more robust against ``unknown theory uncertainties'', namely BSM contributions that the fit does not model.

For the neutrinophilic-scalar and hadrophilic $Z'_B$ models, and for $\nu_4$ mass around 30~GeV, we   found a contrasting situation in which the inclusive $\ell+\met$ channel dominates the combined constraints, while the $\ellmetgamma$ channel provides an independent consistency check. 

We stress that a fully general treatment of BSM effects in $M_W$ measurements is beyond the scope of this work. For a specified model, however, its signal strength and parameters can be included as  additional parameters of interest and fitted simultaneously with $M_W$. Existing likelihood frameworks already profile numerous nuisance parameters associated with experimental and theoretical uncertainties and can be extended to accommodate such model-specific BSM contributions. We therefore advocate including model-specific BSM signal strengths and model parameters as parameters of interest in $M_W$ measurements.

{Besides the BSM applications described above, our study shows that the event rate in the $\ellmetgamma$ channel at the HL-LHC is sufficient for an independent determination of $M_W$ at the $\mathcal{O}(10)$~MeV statistical level, adequate as a cross-check of the inclusive measurement. Realizing this potential will require precision calculations that build on existing results for the $W\gamma$ final state~\cite{Grazzini:2015nwa,Lombardi:2020wju,Cridge:2021hfr,Denner:2014bna} and more general diboson production relevant to $W$-mass measurements~\cite{Chiesa:2020ttl,Pelliccioli:2025com,Lindert:2022qdd,Lombardi:2021rvg,Banerjee:2026wgi,Campbell:2023cha,Campbell:2022uzw,Caola:2015rqy,Biedermann:2017oae,Grazzini:2016ctr,Grazzini:2017ckn,Biedermann:2016guo}.}
{The same strategy could be applied to other channels, such as $WW$ and $WZ$ production. Their combined cross section of $\mathcal{O}(100)$~pb suggests that they could lead to additional determinations of $M_W$ with statistical precision at the $\mathcal{O}(10)$~MeV level, complementing those from the inclusive $\ell+\met$ and $\ellmetgamma$ channels discussed in the main text.}

As the HL-LHC approaches the epoch of inverse-attobarn integrated luminosities, we urge experimental collaborations to strengthen the connection between precision-measurement and new-physics-search efforts, recognizing that measurements of SM parameters are not merely precision tests of the SM but also potentially powerful direct probes of BSM physics.

\section*{Acknowledgments}

KA is supported by NSF grant PHY-2609893 and by the Maryland Center for Fundamental Physics.
SS is supported by the U.S.~Department of Energy under grant No.~DEFG02-13ER41976/DE-SC0009913. 
RF and XW are supported in part by the European Union - Next
Generation EU   Missione 4 - Componente 2 - Investimento 1.1 
 CUP: I53D23000950006 through the MUR PRIN2022 Grant n.202289JEW4. 
The work of XW is supported by the R\&D\&i project PID2023-146686NB-C31, funded by MICIU/AEI/\allowbreak 10.13039/\allowbreak 501100011033/ and by ERDF/EU, and by the Departament de Recerca i Universitats of the Generalitat de Catalunya through the Grup de Recerca 00649 (Codi: 2021 SGR 00649). IFAE is partially funded by the CERCA program of the Generalitat de Catalunya. This publication is part of grant CEX2024-001441-S, funded by MICIU/AEI/\allowbreak 10.13039/\allowbreak 501100011033/.
We are grateful to Navin McGinnis for contributing to the early stages of this
work.
We would also like to thank Ludovica Aperio Bella, Alberto Belloni, Lorenzo Bianchini, Federico Meloni and  Alessandro Vicini for useful discussions.

\appendix
\section{Variations of the systematic uncertainty \label{sec:app-epsilons}}

\begin{figure}[!htb]
    \centering
    \includegraphics[width=\textwidth]{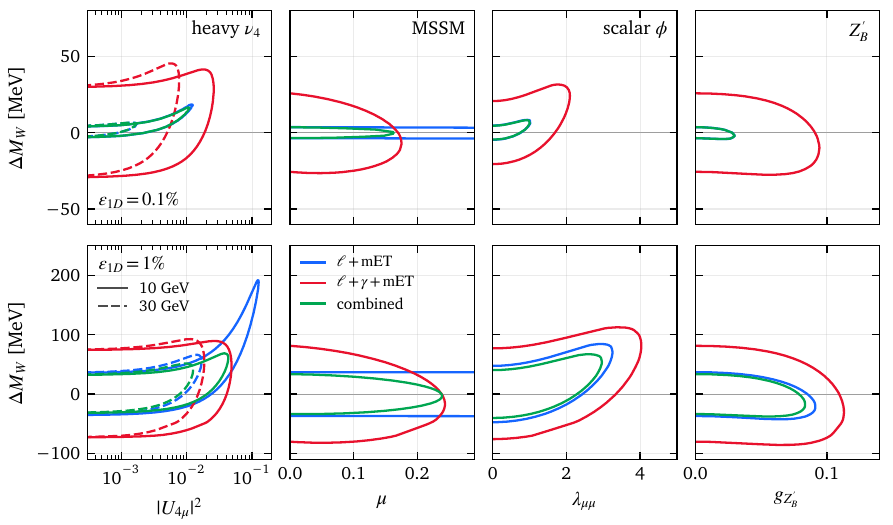}
    \caption{{Same as Fig.~\ref{fig:deltaMW-vs-mu}, for a per-bin systematic $\epsilon_{1D} = 0.1\%$ (top row) and $1\%$ (bottom row). In the heavy-neutrino panels, solid contours are for $m_{\nu_4} = 10$~GeV and dashed ones for $m_{\nu_4} = 30$~GeV. The vertical scale differs between the two rows.}
     }
    \label{fig:eps-variation}
\end{figure}

{The contours in the main text assume a per-bin systematic $\epsilon_{1D} = 0.5\%$. Fig.~\ref{fig:eps-variation} shows how they change for $\epsilon_{1D} = 0.1\%$ and $1\%$, with $\epsilon_{2D}$ rescaled in each case according to Eq.~\eqref{eq:eps-rescale}.}

{At the HL-LHC the $\ell+\met$ channel is limited by systematics rather than by statistics, and its bounds on the BSM couplings and on $M_W$ weaken steadily as $\epsilon_{1D}$ grows. The uncertainty on $M_W$ at vanishing BSM coupling, for instance, grows from about $\pm 4$~MeV at $\epsilon_{1D} = 0.1\%$ to about $\pm 40$~MeV at $1\%$. Improving on these results requires a better control of the systematics, not more data.}

{The $\ellmetgamma$ channel is much less sensitive to $\epsilon_{1D}$, so it carries more weight when the systematics are larger. Its bound on the MSSM signal strength, for example, weakens only from $\mu \leq 0.18$ to $\mu \leq {0.24}$ over the same range. The heavy neutrino with $m_{\nu_4} = 10$~GeV is the clearest example of this.  The degeneracy between the BSM contribution and a shift in $M_W$ is limited only by the systematics, and at $\epsilon_{1D} = 1\%$ the $\ell+\met$ channel allows $\Delta M_W$ up to $+193$~MeV. Adding the photon channel reduces this to {$+69$}~MeV and improves the bound on $|U_{4\mu}|^2$ by almost a factor of three. For the other two models, 
the $\ell+\met$ channel gives the strongest bound for all values of $\epsilon_{1D}$ we considered.}

\FloatBarrier
\bibliographystyle{JHEP}
\bibliography{main.bib}
 
\end{document}